\documentclass[10pt,twocolumn]{article}
\usepackage[margin=0.75in]{geometry}
\usepackage{amsmath,amssymb,booktabs,graphicx,hyperref}
\usepackage[numbers]{natbib}
\usepackage{xcolor}

\title{Knowing the Future or Remembering the Past?\\Plan-Aware Clustering for Reshaping Drone Formations}
\author{Volodymyr Ovcharov\\ Lloid, Inc.}
\date{}

\begin{document}
\maketitle

\begin{abstract}
A drone formation that stretches and contracts on command keeps most of its links but brings them close
to the edge of radio range, and clusters re-form whenever a link crosses it. Every drone carries the
mission plan, so it knows the future shape of the formation; it could also simply remember how far each
link stretched before. We ask when knowing the future beats remembering the past. We rank cluster heads by
the worst link margin the plan predicts over a horizon, and show that straight-line link predictors are
blind at the turning points of a reshape, that route-overlap scores cannot rank links that survive, and
that in a repeating reshape a memory of each link's worst distance over a window $W$ is equivalent to a
plan with horizon $H = W$. In a 256-drone UWB mesh simulation the plan-aware rule re-clusters
$2.4$--$2.9\times$ less often than kinematic and route-overlap predictors, but an ideal memory matches it
whenever the reshape repeats within its window, at every swarm size from 64 to 1024 drones. The plan wins
only where the motion is new: in the first period after a reshape starts (14--18\,\% fewer
re-clusterings), for periods longer than the memory (up to $1.7\times$), and under non-periodic commands,
where a horizon that reaches the next command beats a 120~s memory by 12--15\,\%. Memory in turn wins when
drones fly 10~m or more off their planned slots. A drone should remember what repeats and plan for what
does not.
\end{abstract}

\section{Introduction}\label{sec:intro}
Drone swarms increasingly fly as one formation: a few hundred aircraft hold slots in a shape that the
mission plan moves, turns and reshapes on command. Inside the swarm a mesh network carries telemetry,
commands and ranging. Ultra-wideband (UWB) radios suit it: the frames that carry data also give
centimetre-level ranges between neighbours. Their range is short, so a large swarm is organised into
clusters, and every change of cluster costs a join, a new TDMA slot and a restart of the member's ranging
to its head, exactly when the formation moves.

\begin{figure*}[t]
\centering\includegraphics[width=\textwidth]{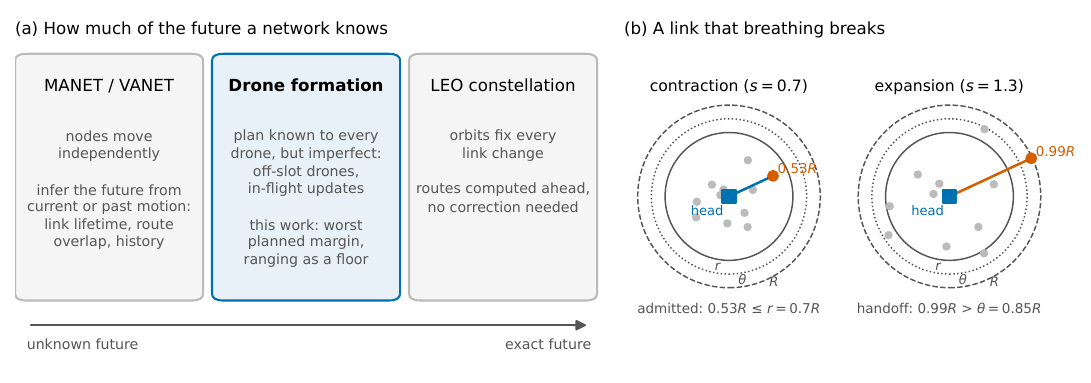}
\caption{(a) Formation swarms between networks with an unknown and an exact future. (b) A link that
breathing breaks: at contraction the member is well inside the reliable range $r$ of its head and is
admitted; at the next expansion it passes the handoff threshold $\theta$ and must re-cluster. Ranging and
motion-based prediction see only the left picture; the plan also knows the right one, and so does a memory
of past distances once the formation has breathed before.}
\label{fig:concept}
\end{figure*}

A reshaping formation is hard on mobility-aware clustering. When it stretches by $\pm 30\,\%$, a member
40~m from its head swings between 28 and 52~m every period, across both the 42~m range of full reception
and the 51~m handoff threshold of our protocol (Fig.~\ref{fig:concept}b). Yet its relative velocity is
small and reverses every half period, so straight-line prediction \cite{su2001mobility,zang2011mpca} fails
exactly at the turning points, and all drones follow the same route, so route overlap
\cite{yang2018navigation} says little. Two sources know better. The mission plan, carried by every drone,
gives the future shape. And a drone that remembers how far each link stretched in the last cycle knows
the next peak without any plan, as history-based clustering does in general
\cite{konstantopoulos2006mobhid,sivavakeesar2004stable}.

This paper asks when the first beats the second. Plans have been used to predict whether a link exists,
for routing \cite{tiwari2008mobility,sliwa2021parrot,wu2025trajqgpsr,hu2022cyber}. In a reshaping
formation most links persist; what the plan changes is how close they come to the edge of range. We
therefore rank cluster heads by the \emph{worst link margin} the plan predicts over a horizon, never
looser than ranging, and compare this rule with kinematic, route-overlap and history predictors inside the
same protocol. Our contributions are:
\begin{itemize}
\item four observations on link prediction in a reshaping formation (Section~\ref{sec:analysis}):
  straight-line predictors are blind at the turning points; the worst planned margin over one period is
  immune to periodic reshaping; route overlap degenerates to ranging; and a memory of the worst distance
  over a window $W$ is, in a repeating reshape, equivalent to a plan horizon $H = W$, but blind to motion
  the window has not seen;
\item a comparison under equal information in a 256-drone UWB TDMA mesh simulation
  (Section~\ref{sec:eval}): the plan-aware rule re-clusters $2.4$--$2.9\times$ less often than the
  kinematic and route-overlap predictors, and an idealised memory of exact distances matches it in every
  repeating reshape we ran;
\item the cases in which the plan beats memory, measured: the onset of a reshape, periods longer than the
  memory, and non-periodic commands, together with the case in which memory beats the plan, drones off
  their planned slots.
\end{itemize}

\section{Related Work}
\paragraph{Mobility-aware clustering.} Clustering for MANETs, VANETs and FANETs picks heads that will
stay in range of their members \cite{lin1997adaptive,basu2001mobic,cooper2017survey,arafat2020routing}.
Link expiration time (LET) predicts how long a pair stays in range under straight-line motion
\cite{su2001mobility}; later schemes combine it with location, weights or signal features
\cite{zang2011mpca,yu2016cmpc,yang2022iwlc,mamalis2025steady}, or predict the distance at a fixed
look-ahead \cite{mukhtaruzzaman2023sdpc}. History-based schemes learn from the past: MobHiD keeps the
sequence of a node's neighbourhoods in a dictionary trie and prefers heads whose neighbours are likely to
stay \cite{konstantopoulos2006mobhid}, and the $(p,t,d)$-clustering of \citet{sivavakeesar2004stable}
predicts from a node's accumulated mobility history. None of them sees a link coming close to the edge of
range while it stays up; the history-based ones see it once it has happened before. We give history its
strongest form, a memory of the exact worst distance of every link, and show where it falls short of the
plan.

\paragraph{Plan- and route-aware networking.} \citet{yang2018navigation} read the time two vehicles stay
neighbours from the overlap of their navigation routes and pick as head the vehicle with the largest
summed residual time. Known flight plans have been used for routing in airborne backbones
\cite{tiwari2008mobility}; PARRoT predicts positions from planned waypoints over a short horizon and feeds
the resulting link lifetime into Q-learning routing \cite{sliwa2021parrot}; Traj-Q-GPSR builds
time-aware neighbour tables from mission trajectories \cite{wu2025trajqgpsr}; \citet{hu2022cyber} derive
from the mission when sub-formations separate and rejoin. A recent digital twin of a UAV swarm predicts
per-link SNR and the active topology from the mission plan to allocate radio resources
\cite{luo2026digitaltwin}. In these works the plan says whether a link exists, or for how long; none
chooses cluster heads, and none ranks links that stay up by how close the plan brings them to the edge
of range. Satellite networks are the limit of a known future: routes follow from the orbits
\cite{werner1997dynamic,araniti2015cgr}. A formation's plan is not exact, so we never let it be looser
than ranging.

\section{System Model and Plan-Aware Head Choice}\label{sec:method}
\paragraph{Formation, radio and MAC.} $N$ drones (256 unless noted) fly in a formation whose shape,
heading and scale are set by a mission plan known to every drone: for every drone and future time it gives
the slot position. The actual position adds a bounded random-walk jitter (2~m). Each drone has a UWB radio
of range $R = 60$~m; in the \emph{range model} the packet reception ratio is 1 up to the reliable range
$r = 0.7R$ and falls linearly to 0 at $R$; a \emph{link-budget model} adds log-normal shadowing
($\sigma = 1$~dB, correlated over 30~m), capture and inter-code interference
\cite{gudmundson1991correlation,lobba2020glossy,ansaripour2023ric3}. The MAC is TDMA with 125~ms
superframes: four cluster windows, shared by clusters on different preamble codes, and a backbone window
with Glossy floods \cite{ferrari2011glossy} that carry time and plans. A cluster holds a head and up to 15
members, each transmitting once per superframe, so every pair is ranged eight times per second. A drone
joins the nearest head with free slots; heads are elected by a weighted score with hysteresis; a head
younger than eight superframes yields to an older neighbouring head; heads merge when one hears the other
with a clearly higher score; a member beyond $\theta = 0.85R$ hands off to a much nearer head.

\paragraph{Planned margin.} Let $d_{ij}(t)$ be the distance between drones $i$ and $j$ and $m = 1 - d/R$
the link margin; ranging gives today's margin $m_{ij}$. Every second, drone $i$ computes the worst
planned margin over a horizon $H$,
\begin{equation}
\hat m_{ij} = \min\Bigl(m_{ij},\; 1 - \max_{t \in [t_0, t_0 + H]} \hat d_{ij}(t) / R\Bigr),
\end{equation}
where $\hat d$ is the planned distance, sampled every second. It is never looser than the measured
margin, so a wrong plan can make a drone more cautious but never more optimistic than ranging. $H$ is one
reshaping period for a periodic plan (30~s unless noted) and reaches the next command for a plan of
one-off reshapes. The protocol uses $\hat m$ in three places: (i) join and edge handoff rank heads by
$\hat m$ and skip heads with $\hat m < 0$; (ii) a young head yields, and a merge goes, only into a head
with $\hat m \ge 0.3$, i.e.\ within $r$ at the planned peak; (iii) in a reshaping formation a young head
with no such head stays head. A drone off its slot (evasion, avoidance) sets an off-plan flag, and the
planned distance of its links is widened by 15~m; a drone that hears a newer plan version widens its
stale plan the same way.

\paragraph{Alternatives under equal information.} The alternatives replace only $\hat m$.
\emph{No plan}: $\hat m = m$. \emph{LET 5~s}: the worst margin over 5~s of straight-line motion from
current positions and velocities. \emph{Route overlap}: following \citet{yang2018navigation}, the share
$\rho$ of the horizon before the planned link first leaves range, from the same plan; $m$ if $\rho = 1$,
$-(1-\rho)$ otherwise. \emph{History} (``hist$W$''): no plan, the worst distance each link had over the
last $W$ seconds, sampled every second and never below today's. History is idealised: it knows the exact
distance of every pair, not only of those that ranged each other. All methods share the election, so the
comparison isolates how future link quality is estimated.

\section{Four Observations}\label{sec:analysis}
As the running example we use uniform breathing: every planned distance is scaled by
$s(t) = 1 + a\sin(2\pi t/T)$, so a link of base length $D$ has planned length $D\,s(t)$. Scaling keeps the
order of distances, so joining the nearest head is never disturbed; only decisions that compare a
distance with a threshold are. A link is \emph{bad} at time $t$ if it is reliable now but the plan later
takes it beyond the handoff threshold: $d(t) \le r$ and $d(t') > \theta$ for some $t' > t$. A predictor
\emph{admits} the link if the distance it predicts stays within $r$; an admitted bad link costs one
re-clustering. For $a = 0.3$ the links with $0.65R < D \le R$ are bad at the trough, i.e.\ most links in
a cluster.

\paragraph{Observation 1 (turning-point blindness).} At a local minimum $t^*$ of $d(t)$ the relative
velocity is perpendicular to the link, so a straight-line predictor gives
$\hat d(t^* + \tau) = \sqrt{d(t^*)^2 + v_\perp^2 \tau^2}$, which does not depend on how far the plan will
stretch the link. When the relative motion is radial, as in breathing, $v_\perp = 0$ and the predictor
returns $d(t^*)$ for every horizon: it admits every bad link that ranging admits. Yields and merges happen
when heads come close, i.e.\ near such minima.

\paragraph{Observation 2 (plan horizon).} The worst planned distance over $[t, t+H]$ never admits a link
that the plan takes beyond $r$ within $H$. For a periodic plan, $H \ge T$ admits no bad link at any
phase, so breathing adds no re-clusterings to those of a rigid formation, whatever $T$.

\paragraph{Observation 3 (route overlap degenerates).} A bad link that stays within $R$ gets residual
share $\rho = 1$, like a link that is reliable throughout; route overlap then ranks by today's distance
and admits bad links as ranging does.

\paragraph{Observation 4 (memory sees only the past).} (a) If the plan has repeated with period $T$ for
at least $W$, the worst distance over $[t - W, t]$ equals the worst planned distance over $[t', t' + W]$
with $t' = t - W$. The decision times at which memory admits a link are those of the plan with $H = W$,
shifted by $W$, so it admits bad links during the same share of the cycle and is immune for $W \ge T$.
(b) A link that stayed within $r$ throughout the window but that the plan later takes beyond $\theta$ (the
first cycle of a new reshape, a command larger than any in the last $W$ seconds) is admitted exactly as
ranging admits it; the plan does not admit it if the stretch beyond $r$ begins within $H$.

\begin{figure*}[t]
\centering\includegraphics[width=\textwidth]{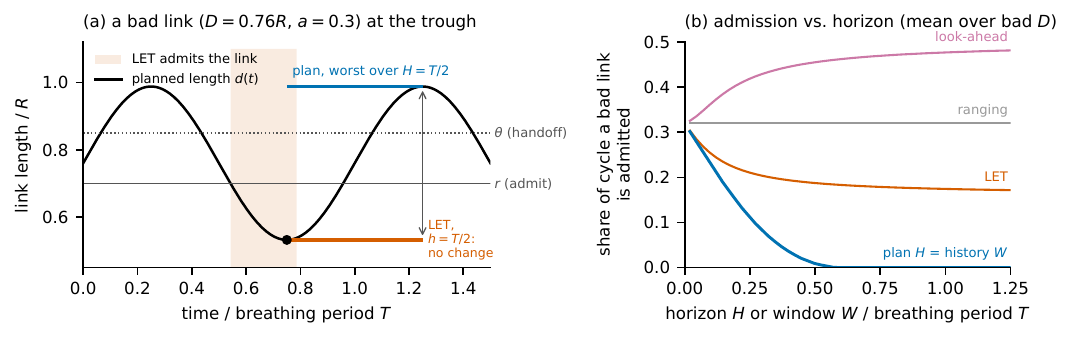}
\caption{Turning-point blindness. (a) At the trough of a bad link the relative velocity is zero, so a
straight-line predictor sees no change over any horizon and admits the link (shaded: the phases in which
LET with $h = T/2$ admits it); the worst planned length over the same horizon reaches the peak.
(b) Share of the cycle in which a bad link is admitted against the horizon (\texttt{paper/theory\_check.py});
the plan with horizon $H$ and memory with window $W = H$ give the same curve (Observation~4a).}
\label{fig:turning}
\end{figure*}

Table~\ref{tab:admit} and Fig.~\ref{fig:turning}b give the share of the breathing cycle in which a bad
link is admitted. Ranging admits it during 32\,\% of the cycle; LET during 17--28\,\% at every horizon,
as Observation~1 predicts; an uncapped look-ahead even more often as its horizon grows. The plan, and
memory with $W = H$, fall to 1\,\% at $H = T/2$ and to zero from $3T/4$.

\begin{table}[t]
\centering
\caption{Share of the breathing cycle in which a bad link is admitted ($a = 0.3$, mean over
$0.65R < D \le R$). $h$ is the horizon of the plan and the window of history.}\label{tab:admit}
\begin{tabular}{rccccc}
\toprule
$h/T$ & ranging & LET & look-ahead & plan & history \\
\midrule
0.10 & 0.321 & 0.253 & 0.363 & 0.230 & 0.230 \\
0.25 & 0.321 & 0.210 & 0.419 & 0.112 & 0.112 \\
0.50 & 0.321 & 0.187 & 0.455 & 0.009 & 0.009 \\
0.75 & 0.321 & 0.179 & 0.470 & 0.000 & 0.000 \\
1.00 & 0.321 & 0.174 & 0.477 & 0.000 & 0.000 \\
\bottomrule
\end{tabular}
\end{table}

\section{Evaluation}\label{sec:eval}
256 drones start at random positions in a $250 \times 250 \times 30$~m block. In the \emph{breathing}
manoeuvre the formation flies at 10~m/s, turns by $90^\circ$ every 20~s and its scale changes by
$\pm 30\,\%$ with a period of 30~s (or 15~s). In the \emph{plan update} a new plan (other turns and period,
a 25\,\% wider formation) is uploaded 5~s before it takes effect, and 10\,\% of the drones make unplanned
15~m excursions. Each run has 25~s of warm-up and 300~s of measurement. The metric is \emph{churn}: cluster
changes per drone and minute. Every method runs on the same seeds; we give means with 95\,\% confidence
intervals over 100 seeds for Table~\ref{tab:methods}, 40 for Section~\ref{sec:history} and 20 elsewhere.

\subsection{Repeating Reshapes: Memory Matches the Plan}
Table~\ref{tab:methods} compares the methods. On the range model the plan-aware rule changes clusters
$2.4$--$2.9\times$ less often than LET or route overlap, and its ping-pong share (a drone returning within
10~s to the head it left) is 0.3--0.5\,\% against 3.8--15\,\%. Route overlap, given the same plan, lands at
the level of LET: its residual share saturates for every link that survives. Memory, however, re-clusters
0.084--0.086 in the two breathing manoeuvres, level with the plan, and 0.177--0.181 in the plan update
against 0.167, with the same ping-pong share as the plan. Both manoeuvres repeat within either window, so
the past shows the next peak as well as the plan does (Observation~4a). Under 1~dB shadowing the plan keeps
a 3--13\,\% lead over memory; Gaussian errors of up to 3~m on the remembered distances change nothing
(0.082--0.086).

The same holds wherever we let the formation repeat itself. In three other reshapes (20 seeds) the plan's
lead over the best kinematic or route-overlap method is smaller, $1.3\times$ from block to column to wedge
(0.227 vs.\ 0.301) and $1.4\times$ in column turns (0.079 vs.\ 0.110), and none when two halves part beyond
range and merge; a 60~s memory is within the confidence interval of the plan in all three (0.235, 0.078,
0.065 vs.\ 0.227, 0.079, 0.073). Growing the swarm from 64 to 1024 drones at constant density, the plan
stays $2.1$--$2.8\times$ below the kinematic and route-overlap methods and memory follows it at every size
(0.053--0.117 vs.\ 0.048--0.120). The plan needs its horizon for this: at $H = T/6$ it is barely better
than route overlap, from $H = 2T/3$ it reaches its floor.

\begin{table}[t]
\centering\small
\caption{Churn (changes per drone and minute) in repeating reshapes, 100 seeds; 95\,\% CI $\le 0.03$.
History: worst exact distance of every link over the last 30 or 60~s, no plan.}
\label{tab:methods}
\setlength{\tabcolsep}{3.5pt}
\begin{tabular}{@{}lcccccc@{}}
\toprule
& \multicolumn{3}{c}{range model} & \multicolumn{3}{c}{budget, $\sigma$ 1 dB}\\
\cmidrule(lr){2-4}\cmidrule(l){5-7}
method & 30 s & 15 s & upd. & 30 s & 15 s & upd.\\
\midrule
no plan       & 0.454 & 0.543 & 0.967 & 0.420 & 0.494 & 0.988\\
LET 5 s       & 0.217 & 0.240 & 0.579 & 0.181 & 0.200 & 0.607\\
route overlap & 0.203 & 0.246 & 0.472 & 0.194 & 0.218 & 0.546\\
history 30 s  & 0.086 & 0.084 & 0.181 & 0.155 & 0.157 & 0.400\\
history 60 s  & 0.085 & 0.085 & 0.177 & 0.151 & 0.154 & 0.409\\
\textbf{plan} & \textbf{0.085} & \textbf{0.083} & \textbf{0.167} & \textbf{0.137} & \textbf{0.149} & \textbf{0.368}\\
\bottomrule
\end{tabular}
\end{table}

\subsection{New Motion: Where the Plan Beats Memory}\label{sec:history}
\begin{figure*}[t]
\centering\includegraphics[width=\textwidth]{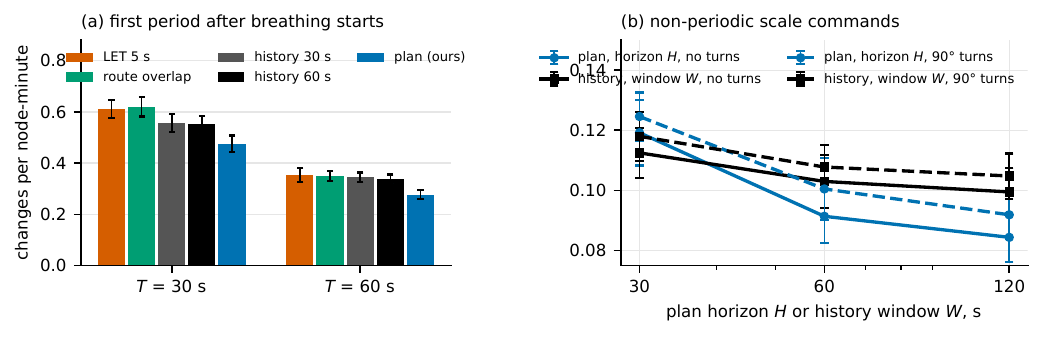}
\caption{Where the plan beats memory, 40 seeds, mean and 95\,\% CI. (a) Churn in the first period after
breathing starts. (b) Non-periodic scale commands: the plan against its horizon $H$, history against its
window $W$; solid without turns, dashed with $90^\circ$ turns.}
\label{fig:history}
\end{figure*}

Observation~4b names three cases in which the past does not contain the next stretch
(Fig.~\ref{fig:history}, Table~\ref{tab:period}, Table~\ref{tab:random}).

\paragraph{Onset.} The formation flies rigid for 60~s and then starts breathing ($a = 0.3$, no turns). In
the first period the plan re-clusters 0.475 per drone and minute at $T = 30$~s and 0.277 at $T = 60$~s;
memory 0.551--0.556 and 0.338--0.346, i.e.\ 14--18\,\% more (95\,\% CI $\le 0.035$); LET and route overlap
0.611--0.620 and 0.351--0.354.

\begin{figure}[t]
\centering\includegraphics[width=\columnwidth]{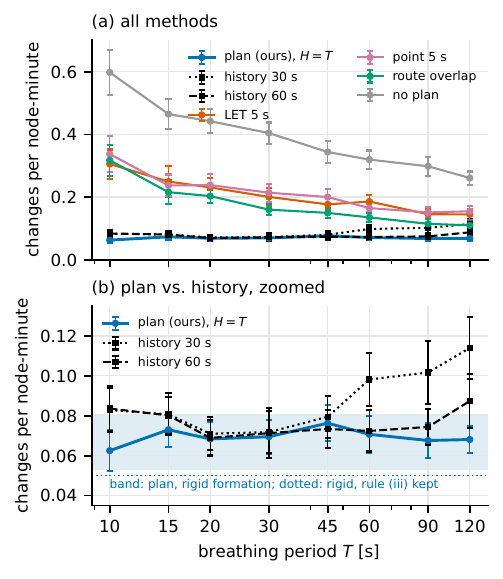}
\caption{Churn against the breathing period (no turns), $H = T$, mean and 95\,\% CI over 20 seeds.
(a) All methods. (b) Plan and history, zoomed. Band: plan in a rigid formation; dotted line: rigid,
with rule (iii) kept for rigid plans.}
\label{fig:period}
\end{figure}

\paragraph{Slow breathing.} We remove the turns and sweep $T$ from 10 to 120~s with $H = T$
(Table~\ref{tab:period}, Fig.~\ref{fig:period}). The plan stays at its rigid-formation level (0.062--0.076
against 0.067) for every $T$, as Observation~2 states, while LET and route overlap stay above theirs at
every period. Memory is level with the plan while its window covers at least two thirds of the period and
pays $1.3$--$1.4\times$ at $W = T/2$ and $1.7\times$ at $W = T/4$, the transition the plan itself shows
against its horizon. At $T = 10$~s memory is also above the plan (0.083--0.084 vs.\ 0.062); this is not
the window length (a 10~s window gives 0.085), and we have not traced it.

\begin{table}[t]
\centering
\caption{Churn under pure breathing ($a = 0.3$, no turns) against the period $T$; plan horizon $H = T$;
h30, h60: history with a 30 or 60~s window. Last row: rigid formation. 20 seeds; 95\,\% CI at most 0.016
for plan and history, 0.072 for the others.}\label{tab:period}
\setlength{\tabcolsep}{3.5pt}
\begin{tabular}{rcccccc}
\toprule
$T$ [s] & plan & h30 & h60 & let5 & rrt & no plan \\
\midrule
10  & 0.062 & 0.083 & 0.084 & 0.305 & 0.317 & 0.598 \\
20  & 0.068 & 0.071 & 0.069 & 0.231 & 0.203 & 0.442 \\
30  & 0.070 & 0.072 & 0.071 & 0.200 & 0.160 & 0.404 \\
60  & 0.071 & 0.098 & 0.072 & 0.186 & 0.135 & 0.320 \\
120 & 0.068 & 0.114 & 0.087 & 0.145 & 0.110 & 0.261 \\
\midrule
rigid & 0.067 & & & 0.043 & 0.061 & 0.130 \\
\bottomrule
\end{tabular}
\end{table}

\paragraph{Non-periodic commands.} The formation now follows a sequence of scale commands: each holds for
10--40~s (uniform), then ramps in 10~s to a new scale drawn from $1 \pm 0.3$, at least 0.15 from the
previous one. The plan knows the sequence; memory only what has been flown. With a 30~s horizon the plan is
worse than memory (0.119 vs.\ 0.103 for $W = 60$~s; ping-pong 1.6\,\% vs.\ 0.4\,\%): the horizon often ends
inside a hold, before the next command. A horizon that reaches the next command removes this: with 120~s
the plan re-clusters 0.084 and 0.092 (without and with turns), while memory gains little from a longer
window (0.100--0.105 at 120~s), because it remembers the last commands, not the next. Paired by seed, the
120~s plan re-clusters $0.015 \pm 0.008$ less than the 120~s memory without turns (lower in 32 of 40 seeds)
and $0.013 \pm 0.008$ less with turns (27 of 40).

\begin{table}[t]
\centering\small
\caption{Non-periodic scale commands: churn and ping-pong share, 40 seeds (95\,\% CI $\le 0.013$).}
\label{tab:random}
\begin{tabular}{lccc}
\toprule
method & no turns & $90^\circ$ turns & ping-pong \\
\midrule
plan, $H = 30$~s  & 0.119 & 0.125 & 1.3--1.6\,\% \\
plan, $H = 60$~s  & 0.091 & 0.101 & 0.2--0.4\,\% \\
\textbf{plan}, $\mathbf{H = 120}$~s & \textbf{0.084} & \textbf{0.092} & 0.2--0.4\,\% \\
history, $W = 30$~s  & 0.113 & 0.118 & 0.2--0.3\,\% \\
history, $W = 60$~s  & 0.103 & 0.108 & 0.2--0.4\,\% \\
history, $W = 120$~s & 0.100 & 0.105 & 0.2--0.3\,\% \\
LET 5~s & 0.136 & 0.129 & 1.4--2.1\,\% \\
route overlap & 0.146 & 0.157 & 1.5--2.1\,\% \\
\bottomrule
\end{tabular}
\end{table}

\subsection{Wrong Plans: Where Memory Beats the Plan}
Errors in the planned breathing do little: an amplitude off by $-30$ to $+20\,\%$ or a phase off by up to
10~s leaves the plan's churn at 0.073--0.095 (20 seeds), since the horizon spans a period and the planned
margin is capped by the measured one. Errors in where the plan puts each drone are another matter.
Table~\ref{tab:offplan} moves every drone a fixed distance $D$ off its planned slot, in a random direction
unknown to the plan. Memory, which never looks at the plan, degrades only as the formation becomes less
regular; the plan, which can only tighten the measured margin, rejects heads that are in fact reliable. Up
to 5~m the two are level; from 10~m on memory wins, and at 30~m the plan is worse than no plan. The off-plan
flag does not help when every drone raises it (0.807 at 15~m): it is meant for a few evading drones.

\begin{table}[t]
\centering
\caption{Every drone $D$ off its planned slot, 30~s manoeuvre: churn, 50 seeds (95\,\% CI at most 0.17).}
\label{tab:offplan}
\small\setlength{\tabcolsep}{4pt}
\begin{tabular}{rccccc}
\toprule
$D$ [m] & plan & history 60 s & LET 5 s & rrt & no plan \\
\midrule
0  & 0.082 & 0.087 & 0.221 & 0.204 & 0.458 \\
5  & 0.092 & 0.086 & 0.226 & 0.204 & 0.455 \\
10 & 0.130 & 0.094 & 0.277 & 0.241 & 0.491 \\
15 & 0.231 & 0.109 & 0.358 & 0.302 & 0.594 \\
20 & 0.339 & 0.137 & 0.503 & 0.392 & 0.691 \\
30 & 1.776 & 0.277 & 0.881 & 0.889 & 1.003 \\
\bottomrule
\end{tabular}
\end{table}

\section{Limitations}\label{sec:limits}
All results are from simulation, mostly on the range model. The history baseline is idealised (exact
distances of every pair), so the comparison favours memory; a MobHiD-style predictor that learns only from
the ranging it has should do no better. The non-periodic commands are one model of a mission: a swarm whose
commands repeat brings memory closer to the plan, and one whose next command is not in the plan when it is
needed reduces the plan to memory. The $T = 10$~s case is untraced.

\section{Conclusion}
A formation that reshapes on command keeps most of its links; what changes is how close they come to the
edge of range. Ranking links by their worst planned margin over a horizon, not by whether they exist,
removes the re-clusterings that reshaping causes: $2.4$--$2.9\times$ fewer than kinematic prediction or
route overlap given the same plan, which fail at the turning points and on links that survive. But a
memory of how far each link stretched does the same whenever the reshape repeats within its window. The
plan is worth what memory has not yet seen: the first cycle of a new manoeuvre (14--18\,\% fewer
re-clusterings), periods longer than the memory (up to $1.7\times$), and commands that change (12--15\,\%
against a 120~s memory, if the horizon reaches the next command). Memory is worth what the plan gets wrong:
drones 10~m or more off their slots. The two fail in opposite places, which suggests the next step: a drone
that checks the plan against ranging, plans for what is new and remembers what repeats.

\bibliographystyle{plainnat}
\bibliography{refs}

\begin{thebibliography}{24}
\providecommand{\natexlab}[1]{#1}
\providecommand{\url}[1]{\texttt{#1}}
\expandafter\ifx\csname urlstyle\endcsname\relax
  \providecommand{\doi}[1]{doi: #1}\else
  \providecommand{\doi}{doi: \begingroup \urlstyle{rm}\Url}\fi

\bibitem[Ansaripour et~al.(2023)Ansaripour, Yarahmadi, Heydariaan, and Gnawali]{ansaripour2023ric3}
Alireza Ansaripour, Aryo Yarahmadi, Milad Heydariaan, and Omprakash Gnawali.
\newblock {RIC3}: Reliability improvement in {UWB} networks using enhanced {CCA} and complex channels.
\newblock In \emph{Proc. IEEE DCOSS-IoT}, 2023.

\bibitem[Arafat and Moh(2020)]{arafat2020routing}
Muhammad~Yeasir Arafat and Sangman Moh.
\newblock Routing in flying ad hoc networks: A comprehensive survey.
\newblock \emph{IEEE Communications Surveys \& Tutorials}, 22\penalty0 (2):\penalty0 1071--1120, 2020.

\bibitem[Araniti et~al.(2015)Araniti, Bezirgiannidis, Birrane, Bisio, Burleigh, Caini, Feldmann, Marchese, Segui, and Suzuki]{araniti2015cgr}
Giuseppe Araniti, Nikolaos Bezirgiannidis, Edward Birrane, Igor Bisio, Scott Burleigh, Carlo Caini, Marius Feldmann, Mario Marchese, John Segui, and Kiyohisa Suzuki.
\newblock Contact graph routing in {DTN} space networks: Overview, enhancements and performance.
\newblock \emph{IEEE Communications Magazine}, 53\penalty0 (3):\penalty0 38--46, 2015.
\newblock \doi{10.1109/MCOM.2015.7060480}.

\bibitem[Basu et~al.(2001)Basu, Khan, and Little]{basu2001mobic}
Prithwish Basu, Naved Khan, and Thomas D.~C. Little.
\newblock A mobility based metric for clustering in mobile ad hoc networks.
\newblock In \emph{Proc. IEEE ICDCS Workshops}, pages 413--418, 2001.
\newblock \doi{10.1109/CDCS.2001.918738}.

\bibitem[Cooper et~al.(2017)Cooper, Franklin, Ros, Safaei, and Abolhasan]{cooper2017survey}
Craig Cooper, Daniel Franklin, Montserrat Ros, Farzad Safaei, and Mehran Abolhasan.
\newblock A comparative survey of {VANET} clustering techniques.
\newblock \emph{IEEE Communications Surveys \& Tutorials}, 19\penalty0 (1):\penalty0 657--681, 2017.
\newblock \doi{10.1109/COMST.2016.2611524}.

\bibitem[Ferrari et~al.(2011)Ferrari, Zimmerling, Thiele, and Saukh]{ferrari2011glossy}
Federico Ferrari, Marco Zimmerling, Lothar Thiele, and Olga Saukh.
\newblock Efficient network flooding and time synchronization with glossy.
\newblock In \emph{Proc. ACM/IEEE IPSN}, pages 73--84, 2011.

\bibitem[Gudmundson(1991)]{gudmundson1991correlation}
Mikael Gudmundson.
\newblock Correlation model for shadow fading in mobile radio systems.
\newblock \emph{Electronics Letters}, 27\penalty0 (23):\penalty0 2145--2146, 1991.
\newblock \doi{10.1049/el:19911328}.

\bibitem[Hu et~al.(2022)Hu, Yang, Gong, Feng, and Zhu]{hu2022cyber}
Die Hu, Shaoshi Yang, Min Gong, Zhiyong Feng, and Xuejun Zhu.
\newblock A cyber--physical routing protocol exploiting trajectory dynamics for mission-oriented flying ad hoc networks.
\newblock \emph{Engineering}, 19:\penalty0 217--227, 2022.
\newblock \doi{10.1016/j.eng.2021.10.022}.

\bibitem[Konstantopoulos et~al.(2006)Konstantopoulos, Gavalas, and Pantziou]{konstantopoulos2006mobhid}
Charalampos Konstantopoulos, Damianos Gavalas, and Grammati Pantziou.
\newblock A mobility aware technique for clustering on mobile ad-hoc networks.
\newblock In \emph{Proc. ICDCN, LNCS 4308}, pages 397--408. Springer, 2006.
\newblock \doi{10.1007/11947950_45}.

\bibitem[Lin and Gerla(1997)]{lin1997adaptive}
Chunhung~Richard Lin and Mario Gerla.
\newblock Adaptive clustering for mobile wireless networks.
\newblock \emph{IEEE Journal on Selected Areas in Communications}, 15\penalty0 (7):\penalty0 1265--1275, 1997.
\newblock \doi{10.1109/49.622910}.

\bibitem[Lobba et~al.(2020)Lobba, Trobinger, Vecchia, Istomin, and Picco]{lobba2020glossy}
Diego Lobba, Matteo Trobinger, Davide Vecchia, Timofei Istomin, and Gian~Pietro Picco.
\newblock Concurrent transmissions for multi-hop communication on ultra-wideband radios.
\newblock In \emph{Proc. EWSN}, pages 132--143, 2020.

\bibitem[Luo et~al.(2026)Luo, Wang, and Cheng]{luo2026digitaltwin}
Qingyun Luo, Jingqing Wang, and Wenchi Cheng.
\newblock Control-certified wireless resource allocation for digital-twin-enabled {UAV} swarms.
\newblock arXiv:2605.17791, 2026.

\bibitem[Mamalis and Perlitis(2025)]{mamalis2025steady}
Basilis Mamalis and Marios Perlitis.
\newblock Steady and energy-efficient multi-hop clustering for flying ad-hoc networks ({FANETs}).
\newblock \emph{International Journal of Computer Applications}, 2025.
\newblock December 2025 edition; arXiv:2512.00623.

\bibitem[Mukhtaruzzaman and Atiquzzaman(2023)]{mukhtaruzzaman2023sdpc}
Mohammad Mukhtaruzzaman and Mohammed Atiquzzaman.
\newblock Stable dynamic feedback-based predictive clustering protocol for vehicular ad hoc networks.
\newblock \emph{Computer Networks}, 235:\penalty0 109960, 2023.
\newblock \doi{10.1016/j.comnet.2023.109960}.

\bibitem[Sivavakeesar et~al.(2004)Sivavakeesar, Pavlou, and Liotta]{sivavakeesar2004stable}
S.~Sivavakeesar, G.~Pavlou, and A.~Liotta.
\newblock Stable clustering through mobility prediction for large-scale multihop intelligent ad hoc networks.
\newblock In \emph{Proc. IEEE Wireless Communications and Networking Conference (WCNC)}, pages 1488--1493, 2004.

\bibitem[Sliwa et~al.(2021)Sliwa, Sch{\"u}ler, Patchou, and Wietfeld]{sliwa2021parrot}
Benjamin Sliwa, Cedrik Sch{\"u}ler, Manuel Patchou, and Christian Wietfeld.
\newblock {PARRoT}: Predictive ad-hoc routing fueled by reinforcement learning and trajectory knowledge.
\newblock In \emph{Proc. IEEE 93rd Vehicular Technology Conference (VTC2021-Spring)}, 2021.
\newblock arXiv:2012.05490.

\bibitem[Su et~al.(2001)Su, Lee, and Gerla]{su2001mobility}
William Su, Sung-Ju Lee, and Mario Gerla.
\newblock Mobility prediction and routing in ad hoc wireless networks.
\newblock \emph{International Journal of Network Management}, 11\penalty0 (1):\penalty0 3--30, 2001.
\newblock \doi{10.1002/nem.386}.

\bibitem[Tiwari et~al.(2008)Tiwari, Ganguli, Sampath, Anderson, Shen, Krishnamurthi, Yadegar, Gerla, and Krzysiak]{tiwari2008mobility}
A.~Tiwari, A.~Ganguli, A.~Sampath, D.~Anderson, B.~Shen, N.~Krishnamurthi, J.~Yadegar, M.~Gerla, and D.~Krzysiak.
\newblock Mobility aware routing for the airborne network backbone.
\newblock In \emph{Proc. IEEE MILCOM}, pages 1--7, 2008.
\newblock \doi{10.1109/MILCOM.2008.4753313}.

\bibitem[Werner(1997)]{werner1997dynamic}
Markus Werner.
\newblock A dynamic routing concept for {ATM}-based satellite personal communication networks.
\newblock \emph{IEEE Journal on Selected Areas in Communications}, 15\penalty0 (8):\penalty0 1636--1648, 1997.
\newblock \doi{10.1109/49.634801}.

\bibitem[Wu et~al.(2025)Wu, Jiang, Chen, Xu, Pang, Gao, and Xia]{wu2025trajqgpsr}
Mingwei Wu, Bo~Jiang, Siji Chen, Hong Xu, Tao Pang, Mingke Gao, and Fei Xia.
\newblock {Traj-Q-GPSR}: A trajectory-informed and {Q}-learning enhanced {GPSR} protocol for mission-oriented {FANETs}.
\newblock \emph{Drones}, 9\penalty0 (7):\penalty0 489, 2025.
\newblock \doi{10.3390/drones9070489}.

\bibitem[Yang et~al.(2022)Yang, Yu, Chen, Yang, Hu, and Wu]{yang2022iwlc}
Xinwei Yang, Tianqi Yu, Zhongyue Chen, Jianfeng Yang, Jianling Hu, and Yingrui Wu.
\newblock An improved weighted and location-based clustering scheme for flying ad hoc networks.
\newblock \emph{Sensors}, 22\penalty0 (9):\penalty0 3236, 2022.
\newblock \doi{10.3390/s22093236}.

\bibitem[Yang et~al.(2018)Yang, Wu, Chen, Lin, and Chen]{yang2018navigation}
Zhiwei Yang, Weigang Wu, Yishun Chen, Xiaola Lin, and Xiang Chen.
\newblock Navigation route based stable clustering for vehicular ad hoc networks.
\newblock In \emph{Communications and Networking (ChinaCom 2017)}, volume 237 of \emph{LNICST}, pages 552--562. Springer, 2018.
\newblock \doi{10.1007/978-3-319-78139-6_54}.

\bibitem[Yu et~al.(2016)Yu, Ru, Fang, and Jia]{yu2016cmpc}
Yunlong Yu, Le~Ru, Kun Fang, and Xufeng Jia.
\newblock Comprehensive mobility prediction based clustering algorithm for ad hoc {UAV} networks.
\newblock In \emph{Proc. 4th Int. Conf. on Machinery, Materials and Computing Technology (ICMMCT)}, volume~60 of \emph{Advances in Engineering Research}. Atlantis Press, 2016.
\newblock \doi{10.2991/icmmct-16.2016.121}.

\bibitem[Zang and Zang(2011)]{zang2011mpca}
Chunhua Zang and Shouhong Zang.
\newblock Mobility prediction clustering algorithm for {UAV} networking.
\newblock In \emph{Proc. IEEE GLOBECOM Workshops}, pages 1158--1161, 2011.
\newblock \doi{10.1109/GLOCOMW.2011.6162360}.

\end{thebibliography}
\end{document}